\documentclass[
reprint,preprintnumbers,
amsmath,amssymb,
]{revtex4-2}

\usepackage{amsmath}
\usepackage{amssymb}
\usepackage{graphicx}
\usepackage{dcolumn}
\usepackage{bm}
\usepackage{hyperref}
\usepackage{placeins}
\usepackage{booktabs}
\usepackage{amsthm}
\usepackage{xcolor}
\theoremstyle{plain}

\theoremstyle{definition}

\AtBeginDocument{\def\Eprint#1#2{}}
\begin{document}


\title{Photonic Domain Transformation for Photonic In-Sensor Computing}

\author{Satoshi Sunada}
\email{sunada@se.kanazawa-u.ac.jp}
\affiliation{%
Faculty of Mechanical Engineering, Institute of Science and Engineering,
Kanazawa University, Kakuma-machi, Kanazawa, Ishikawa, 920-1192, Japan}

\author{Yuito Ito}
\affiliation{%
Graduate School of Natural Science and Technology, Kanazawa University,
Kakuma-machi, Kanazawa, Ishikawa, 920-1192, Japan}

\author{Atsushi Uchida}
\affiliation{Department of Information and Computer Sciences, Saitama University, Saitama, 338-8570, Japan}

\date{\today}
\preprint{This work has been submitted to the IEEE for possible publication.}
\preprint{Copyright may be transferred without notice, after which this version may no longer be accessible.}

\begin{abstract}
Light carries information in several physical domains, or degrees of freedom: space, time, wavelength, and polarization. Optical sensors encode a measurand in the domains determined by the sensing physics, whereas photonic processors exploit the domains that their hardware can handle most efficiently. These domains rarely coincide, and the mismatch is conventionally resolved through optoelectronic conversion, memory, and re-modulation, which reintroduce the latency, bandwidth, and energy bottlenecks that photonic computing aims to remove. Moreover, the large disparity between optical and electronic bandwidths creates an additional mismatch in time scales. Here, we propose photonic domain transformation (PDT), a concept that relocates information among optical domains to address both mismatches, and formulate it as a composition of elementary inter-domain transformations. We classify PDTs into permutation and mixing types and state a necessary node-budget condition for preserving task-relevant information. We review two realizations based on complex-medium mixing: a space-to-time PDT that uses high-speed speckle pattern switching for single-channel image processing, and a time-to-space PDT that bridges the time-scale mismatch. Finally, we discuss the potential of PDT as an all-optical interface for photonic in-sensor computing.
\end{abstract}

\maketitle

\section{Introduction}\label{sec:intro}
In-sensor and near-sensor computing aim to process information directly at or near the point of acquisition, thereby reducing the need to transfer raw sensor data to external processors~\cite{Zhou2020,Mennel2020}. Photonic computing is a promising approach to realizing this vision, as optical neural networks, photonic tensor cores, and photonic reservoir computers have demonstrated ultrafast information processing with low latency~\cite{Wetzstein2020,McMahon2023,Abdalla2026}. Moreover, the compatibility of photonic processors with optical signals generated by many sensors offers an opportunity to perform computation directly in the optical domain, potentially enabling photonic in-sensor computing without intermediate optical-to-electrical conversion.

In practice, however, this requires direct optical interfacing between sensing and processing units, which remains challenging. Without such interfacing, as in conventional camera-based machine vision, an optical image is converted into electrical signals and stored in memory before being modulated back onto light for photonic processing. This optical--electrical--optical (O/E/O) round trip ties the overall processing rate to the frame rate of the image sensor, typically tens to hundreds of hertz in continuous operation, which reduces the speed advantage of the photonic processor. Existing approaches that process images directly as light either rely on bulk free-space optics, such as multilayer optical encoders and diffractive processors~\cite{Wang2023,Chen2023}, or couple individual pixels to separate ports of a photonic chip~\cite{Ashtiani2022,Wu2024,Cao2026}, limiting the achievable image size. Moreover, because these approaches primarily exploit the spatial domain, they make limited use of wavelength and time multiplexing, restricting their scalability.

A different but related bottleneck arises in the processing of fast temporal signals. Optical signals can carry bandwidths far beyond those accessible to photodetectors and analog-to-digital converters (ADCs). Consequently, broadband optical signals cannot be fully detected and processed by conventional electronic systems, whose measurement capabilities are ultimately limited by detector bandwidth and ADC sampling rate~\cite{Valley2007,Fang2025,Khilo2012}.

We argue that both bottlenecks stem from a \emph{domain mismatch}. Light carries information in four domains: space (pixels, ports, and spatial modes, including orbital-angular-momentum modes), time, wavelength, and polarization. The sensing physics determines the domains in which a measurand is encoded. For example, an image is represented by a spatial pattern, a vibration or radio-frequency (RF) signal by a temporal waveform, and a spectrum by a wavelength distribution. Photonic processors, in contrast, exploit the domains that their hardware handles most efficiently, often several domains in parallel~\cite{Appeltant2011,Duport2016,Xu2021,Feldmann2021,Sludds2022,Ou2025,Luan2026,Bente2025,Petrini2026}. 
Direct optical interfacing has so far been achieved mainly when these domains coincide, as in a spectral sensor feeding a wavelength-multiplexed processor~\cite{Xiao2026} and the spatial-domain image processors described above~\cite{Wang2023,Chen2023,Ashtiani2022,Wu2024,Cao2026}. In general, however, since they rarely coincide, efficient and low-latency integration of optical sensing and photonic processing requires redistributing information into the domains that a processor can exploit.
In addition, the time-scale mismatch between optical and electronic systems must be addressed to transfer information to the electronic domain without sacrificing the bandwidth available in light.

Conversions between optical domains have been studied in various contexts, including femtosecond pulse shaping and time-to-space conversion~\cite{Weiner1998}, dispersive Fourier transformation and photonic time stretch~\cite{Coppinger1999,Goda2013,Mahjoubfar2017}, ultrafast imaging~\cite{Goda2009,Nakagawa2014,Liang2018}, and temporal imaging based on space--time duality~\cite{Kolner1994,Salem2013}. These techniques were developed mainly for measurement and communication, and they typically realize well-defined one-to-one mappings using ultrashort pulses, whose duration sets the time window of each mapping.
For computing, complex media and photonic reservoirs driven by continuous-wave (CW) light can instead mix information across domains on continuous signal streams~\cite{Abdalla2026,Sunada2021,Rafayelyan2020,Butschek2022}.
A general framework is therefore needed that builds on such one-to-one domain conversions and also covers mixing processes.

\begin{figure*}[!t]
\centering
\includegraphics[width=1.5\columnwidth]{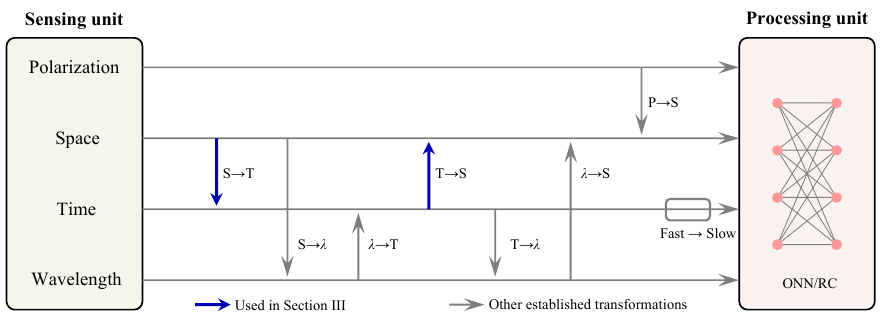}
\caption{Conceptual schematic of PDT. Lanes represent the domains of light (S: space, T: time, $\lambda$: wavelength, P: polarization); arrows denote elementary inter-domain transformations. The path from the sensing lanes to the processing lanes is a composite PDT. The processing unit can be a photonic processor, such as an optical neural network (ONN) or a reservoir computer (RC), or an optoelectronic detection system with low-bandwidth photodetectors and ADCs. ``Fast$\to$Slow'' denotes conversion to the time scale of electronic detection, as in the photonic time-stretch ADC (T$\to\lambda\to$T) or the T$\to$S PDT for broadband detection (Section~\ref{sec:t2s}).}
\label{fig:concept}
\end{figure*}

\begin{figure}[!t]
\centering
\includegraphics[width=\columnwidth]{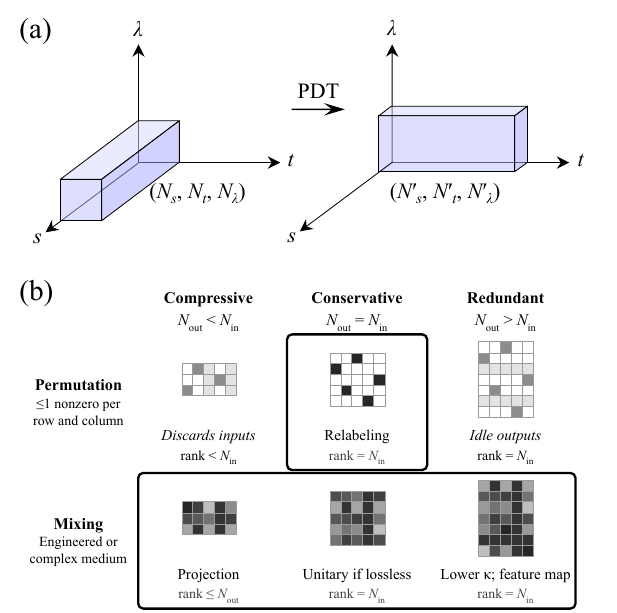}
\caption{(a) PDT as a reallocation of the node budget (polarization omitted). Each box represents a domain allocation $\mathbf{n}$: its edges are the node counts of the domains, and its volume is the total node count $N$. (b) Structure of $\mathbf{T}$ (rows: output nodes; columns: input nodes) in each node-count regime. A permutation-type PDT is nontrivial only in the conservative regime, whereas a mixing-type PDT can cover all node-count regimes.}
\label{fig:volume}
\end{figure}

In this paper, we propose \emph{photonic domain transformation} (PDT), a framework for directly interfacing optical devices that operate in different domains, such as sensors, photonic processors, and detectors. Whereas multidimensional photonic computing uses several domains in parallel~\cite{Ou2025,Luan2026,Bente2025}, PDT relocates information between domains (Figs.~\ref{fig:concept} and~\ref{fig:volume}). Here, we apply it to photonic in-sensor computing to address the mismatch between sensor outputs and processor inputs as well as the optical--electronic bandwidth mismatch. We present a necessary node-budget condition for PDT, which shows how resources in one domain can be exchanged for those in another without losing task-relevant information. A particular focus is on complex-medium mixing-type PDTs, in which a multimode fiber or a photonic reservoir scrambles information across domains without precise device design or a detailed model of the transformation. Using such mixing, we review two realizations: a space-to-time PDT that compresses an image into a single-channel temporal signal for gigahertz-rate photonic processing~\cite{Yamaguchi2023}, addressing the sensor--processor mismatch, and a time-to-space PDT for addressing the bandwidth mismatch~\cite{Ito2026,Ito2026rsa}.

This paper is organized as follows. Section~\ref{sec:concept} introduces PDT as a composition of elementary inter-domain transformations, classifies PDTs into permutation and mixing types, and derives the node-budget condition. Section~\ref{sec:random} reviews the two realizations, and Section~\ref{sec:discussion} discusses the open challenges and prospects of PDT.

\section{Concept and Theory of Photonic Domain Transformation}\label{sec:concept}

\subsection{Optical Domains and Computational Nodes}
Consider the optical field after the sensing process, $\mathbf{E}(\mathbf{r},t,\lambda)$, whose two transverse components carry the polarization. With a finite aperture, observation window, optical bandwidth, and two polarization states, the field can be represented, to within a given noise level, by a finite number of independent coefficients~\cite{Miller2019}. We arrange these coefficients into a node tensor
\begin{equation}
\mathbf{x}_{\mathrm{in}}\in\mathbb{F}^{N_s\times N_t\times N_\lambda\times N_p},\qquad N_{\mathrm{in}}=N_sN_tN_\lambda N_p ,
\label{eq:tensor}
\end{equation}
where $\mathbb{F}=\mathbb{C}$ for field amplitudes and $\mathbb{F}=\mathbb{R}$ for intensities, $N_s$ is the number of spatial nodes (resolvable pixels, guided modes, or ports), $N_t\simeq 2BT_{\mathrm{w}}$ is the number of temporal samples for a baseband spectrum of bandwidth $B$ over a window $T_{\mathrm{w}}$, $N_\lambda$ is the number of spectral channels, and $N_p\le 2$ for fields, whereas intensity-based processing can use up to four Stokes parameters, as in degree-of-polarization computing~\cite{Petrini2026}. We call $\mathbf{n}=(N_s,N_t,N_\lambda,N_p)$ the \emph{domain allocation} of the signal.

A sensor determines the allocation of its output, $\mathbf{n}_{\mathrm{in}}$, whereas a processor accepts a different allocation, $\mathbf{n}_{\mathrm{out}} = (N_s',N_t',N_\lambda',N_p')$, set by its port count, bandwidth, and multiplexing scheme or, when the signal is detected directly, by the bandwidth of the detectors and ADCs. The sensing map converts the physical measurand $\theta$ into an input vector $\mathbf{x}_{\mathrm{in}}=\mathcal{S}(\theta)$, which the PDT transforms into $\mathbf{x}_{\mathrm{out}} = \mathcal{T}(\mathbf{x}_{\mathrm{in}})$ for input to a photonic processor.
Accordingly, the overall system output is represented as
\begin{equation}
\mathbf{y}=\mathcal{R}\circ\mathcal{P}(\mathbf{x}_{\mathrm{out}})=\mathcal{R}\circ\mathcal{P}\circ\mathcal{T}\circ\mathcal{S}(\theta),
\label{eq:chain}
\end{equation}
where $\mathcal{P}$ and $\mathcal{R}$ denote the photonic processor and readout (detection followed by a trained decoding layer), respectively. $\mathcal{T}$ and $\mathcal{P}$ need not be separate devices; a single photonic processor can serve as both, followed only by a linear readout, as in the time-to-space PDT of Section~\ref{sec:t2s}.

\subsection{Definition}\label{sec:concept-definition}
We define PDT as an optical-domain mapping $\mathcal{T}$ that changes the domain allocation of a signal, $\mathbf{n}_{\mathrm{in}}\mapsto\mathbf{n}_{\mathrm{out}}$, while preserving the information required by the downstream processor. For a linear PDT, i.e., one that is linear in the optical field or, for incoherent superposition, in the optical intensity,
\begin{equation}
\mathrm{vec}(\mathbf{x}_{\mathrm{out}})=\mathbf{T}\,\mathrm{vec}(\mathbf{x}_{\mathrm{in}}),\qquad \mathbf{T}\in\mathbb{F}^{N_{\mathrm{out}}\times N_{\mathrm{in}}},
\label{eq:linear}
\end{equation}
where $\mathrm{vec}(\cdot)$ denotes a vectorization operator, and $N_{\mathrm{out}}=N_s'N_t'N_\lambda'N_p'$. A practical PDT can be built by cascading elementary transformations:
\begin{equation}
\mathcal{T}=\mathcal{T}_K\circ\cdots\circ\mathcal{T}_2\circ\mathcal{T}_1 .
\label{eq:compose}
\end{equation}

Figure~\ref{fig:concept} illustrates the concept in Eq.~\eqref{eq:compose} using a ladder-lottery analogy (known as an amida-kuji in Japan), in which domains correspond to lanes, elementary transformations to rungs, and the path from the sensing lanes to the processing lanes represents the composite PDT. 
Each elementary transformation acts mainly on a pair of domains and is labeled by that pair, denoted by S (space), T (time), $\lambda$ (wavelength), and P (polarization).
For example, serial time-encoded amplified microscopy (STEAM)~\cite{Goda2009} converts spatial information into wavelength (S$\to\lambda$) and then into time ($\lambda\to$T), enabling continuous imaging at 6.1~Mfps. Similarly, the photonic time-stretch ADC~\cite{Coppinger1999} maps an RF waveform from the time domain to the wavelength domain using a chirped optical pulse (T$\to\lambda$), and then stretches it in time by further dispersion ($\lambda\to$T), enabling its digitization by a slower electronic ADC. 
A PDT may also distribute one domain over several, e.g., S$\to$(T,\,$\lambda$) with wavelength-division multiplexing (WDM) (Section~\ref{sec:s2t}).
Table~\ref{tab:elementary} summarizes these and other representative PDTs by class (Section~\ref{sec:classes}) and node-count regime (Section~\ref{sec:budget}).

\subsection{Classes of PDT}\label{sec:classes}
Focusing on linear PDTs for simplicity, we classify them by the structure of $\mathbf{T}$ in the natural node basis of each domain, namely pixels or modes (space), time slots or RF channels (time), wavelength channels, and polarization states, in which the sensor writes and the processor reads. The basis must be specified, because any linear map becomes diagonal in suitable bases.

\subsubsection{Permutation-type PDT} $\mathbf{T}$ has at most one nonzero entry in each row and column, i.e., each input node is routed to at most one output node:
\begin{equation}
\mathrm{vec}(\mathbf{x}_{\mathrm{out}})=\mathbf{D}\,\mathbf{\Pi}\,\mathrm{vec}(\mathbf{x}_{\mathrm{in}}),
\label{eq:perm}
\end{equation}
where $\mathbf{\Pi}$ is a (partial) permutation matrix and $\mathbf{D}$ is a diagonal matrix of losses. Such a PDT changes the domain to which each node belongs but not its value. For a full permutation $N_{\mathrm{out}}=N_{\mathrm{in}}$ with nonzero transmission, its inverse, $\mathbf{\Pi}^{\top}\mathbf{D}^{-1}$, requires no computation, and $\mathbf{x}_{\mathrm{in}}$ can be read directly from an output image, a waveform, or a spectrum. Examples include wavelength demultiplexing by an arrayed waveguide grating (AWG)~\cite{Smit1996} ($\lambda\to$S), polarization splitting~\cite{Dai2011} (P$\to$S), dispersive wavelength-to-time mapping~\cite{Goda2013} ($\lambda\to$T), direct (non-Fourier) space-to-time pulse shaping and holographic time-to-space conversion~\cite{Leaird2001,Weiner1998} (S$\leftrightarrow$T), RF tagging~\cite{Diebold2013} (S$\to$RF frequency (T)), and sequentially timed all-optical mapping photography (STAMP)~\cite{Nakagawa2014} (T$\to\lambda\to$S)  [Table~\ref{tab:elementary}(a)]. In the PDT framework, for instance, STAMP can be viewed as directing the $k$th frame of an image to the $k$th region of an image sensor via the wavelength $\lambda_k$, i.e., $(N_s,N_t,1,1)\mapsto(N_sN_t,1,1,1)$ with $\mathbf{\Pi}=\mathbf{I}$. These PDTs require precisely designed optics and, in most cases, ultrashort pulses or frequency combs. Because $\mathrm{rank}\,\mathbf{T}$ equals the number of routed nodes, they can change the node count only by discarding nodes or adding idle ones.

\subsubsection{Mixing-type PDT} 
Mixing-type PDTs comprise all other linear PDTs, in which at least one row or column of $\mathbf{T}$ has several nonzero entries:
\begin{equation}
\mathrm{vec}(\mathbf{x}_{\mathrm{out}})=\mathbf{A}\,\mathrm{vec}(\mathbf{x}_{\mathrm{in}}),
\label{eq:static}
\end{equation}
where $\mathbf{A}$ is in general dense. Such a PDT discards the node-wise correspondence of $\mathbf{x}_{\mathrm{in}}$ and needs to preserve only the task-relevant information. Therefore, it can compress information into fewer nodes or distribute it over more nodes.

Because $\mathbf{x}_{\mathrm{in}}$ includes the temporal nodes, Eq.~\eqref{eq:static} also describes a medium with memory, for which $\mathbf{A}$ may be a block-Toeplitz matrix in time and its blocks sample the impulse responses of the medium. In \emph{engineered} mixing, $\mathbf{A}$ is designed or trained, as in diffractive networks that encode an image into a spectrum~\cite{Li2021} (S$\to\lambda$), and single-pixel and ghost imaging with designed or pseudorandom mask sequences~\cite{Edgar2019,Duarte2008} (S$\to$T) [Table~\ref{tab:elementary}(b)]. In \emph{complex-medium} mixing, $\mathbf{A}$ is fixed by a complex medium, such as a multimode fiber, a scattering medium, or a photonic reservoir, and is calibrated, as in speckle spectrometers~\cite{Redding2013} ($\lambda\to$S), frequency-diverse metamaterial apertures for microwave imaging~\cite{Hunt2013} (S$\to\lambda$ (frequency); a microwave analog), and speckle-based projections for image recognition and ghost imaging~\cite{Hanawa2022,Yamaguchi2023} (S$\to$T) with their WDM~\cite{Motooka2026} (S$\to$(T,\,$\lambda$)) and dual-comb~\cite{Wan2026_LPR} (S$\to\lambda\to$RF frequency (T)) variants [Table~\ref{tab:elementary}(c)].

Complex-medium mixing PDTs require neither design nor a physical model of the medium, and their high-dimensional mixing provides the diversity exploited in reservoir computing~\cite{Sunada2021,Rafayelyan2020}. Moreover, those driven by CW light operate on continuous signal streams, requiring neither synchronization of the input with optical pulses nor its confinement to finite pulse windows.
Their costs are calibration, because the task or inverse map must be learned from data, and the stability needed to keep the calibration valid.

\emph{Nonlinearity} is an attribute of all classes rather than a separate class. Square-law detection of interfering fields makes many PDTs nonlinear in the field, which hinders exact reconstruction but helps when the PDT serves as a feature map~\cite{Xia2024}.

\begin{table*}[!tbp]
\centering
\caption{Representative Elementary and Composite PDTs.}
\label{tab:elementary}
\def\baselinestretch{1}\scriptsize\setlength{\tabcolsep}{3pt}
\begin{tabular}{@{}>{\raggedright\arraybackslash}p{2.4cm}>{\raggedright\arraybackslash}p{1.5cm}>{\raggedright\arraybackslash}p{7.6cm}>{\raggedright\arraybackslash}p{2.1cm}>{\raggedright\arraybackslash}p{2.0cm}@{}}
\toprule
Transformation & Ref. & Mechanism & Light source & Node count \\
\midrule
\multicolumn{5}{@{}l}{\textit{(a) Permutation}} \\
S $\leftrightarrow$ T & \cite{Leaird2001,Weiner1998} & Direct (non-Fourier) space-to-time pulse shaping; spectral holography & Pulsed (fs) & Conservative \\
S $\to$ RF (T) & \cite{Diebold2013,Wu2025face} & Beat-frequency tagging by acousto-optic deflectors (FIRE, FACE) & CW + AOD & Conservative \\
S $\to\lambda\to$ T & \cite{Goda2009} & Space-to-wavelength mapping by a 2D spatial disperser; amplified dispersive Fourier transformation (STEAM) & Pulsed & Conservative \\
T $\to\lambda\to$ S & \cite{Nakagawa2014} & Temporal mapping by a chirped daughter-pulse train; spatial mapping by spectral dispersion (STAMP) & Pulsed (fs) & Conservative \\
T $\to\lambda\to$ T & \cite{Coppinger1999,Mahjoubfar2017} & Chirped-pulse modulation and dispersive stretching (photonic time-stretch ADC) & Pulsed (chirped) & Conservative \\
T $\leftrightarrow\lambda$ & \cite{Kolner1994,Salem2013} & Time lens with matched dispersion (temporal 2-f system) & --- & Conservative \\
$\lambda\to$ T & \cite{Goda2013} & Dispersive Fourier transformation & Pulsed & Conservative \\
\midrule
\multicolumn{5}{@{}l}{\textit{(b) Engineered mixing}} \\
S $\to\lambda$ & \cite{Li2021} & Spectrally encoding diffractive network & Broadband THz pulse & Compressive \\
S $\to$ T & \cite{Duarte2008,Edgar2019} & Structured mask sequences with single-pixel detection (single-pixel and computational ghost imaging) & --- & Set by mask count \\
T $\to$ S & \cite{Gao2014} & Coded aperture and streak-camera shearing (CUP) & --- & Compressive \\
\midrule 
\multicolumn{5}{@{}l}{\textit{(c) Complex-medium mixing}} \\
S $\to\lambda$ (frequency) & \cite{Hunt2013} & Frequency-diverse random-mode metamaterial aperture (microwave) & Swept microwave & Compressive \\
S $\to$ T & \cite{Hanawa2022,Yamaguchi2023} & GHz-rate speckle projection & CW & Compressive or redundant \\
S $\to$ (T,$\lambda$) & \cite{Motooka2026} & Wavelength-division-multiplexed speckle projection for ghost imaging & CW & Compressive or redundant \\
S $\to\lambda\to$ RF (T) & \cite{Wan2026_LPR} & Comb-line speckle and dual-comb readout & Dual comb & Compressive \\
T $\to\lambda$ & \cite{Butschek2022} & Comb-line coupling by an intracavity phase modulator in a fiber-loop reservoir & CW (EO comb) & Redundant \\
T $\to\lambda\to$ S & \cite{Sefler2018,Borlaug2021} & Time-to-wavelength mapping on a chirped pulse; multimode fiber or waveguide speckle & Pulsed (chirped) & Compressive \\
T $\to$ S & \cite{Ito2026,Ito2026rsa} & Dynamic mixing in a photonic reservoir & CW & Compressive to redundant \\
$\lambda\to$ S & \cite{Redding2013,Yang2021,Xiong2020} & Disordered chip; multimode-fiber speckle with one-photon (spectrum) or two-photon (spectral phase) detection & --- & --- \\
$\lambda\to$ T & \cite{Murray2023} & Rayleigh-backscattering speckle of a gated probe pulse in single-mode fiber & Pulsed (gated CW) & Compressive \\
P $\to$ S & \cite{Petrini2026} & Vector scattering of a DOP/SOP-encoded beam by diffusers; intensity speckle detection & CW & --- \\
\bottomrule
\multicolumn{5}{@{}p{\textwidth}@{}}{S: space; T: time; $\lambda$: wavelength; P: polarization; RF (T): RF-frequency channels as the node basis of T. ---: Not applicable or configuration dependent. AOD: acousto-optic deflector; EO: electro-optic; CUP: compressed ultrafast photography; FIRE: fluorescence imaging using radiofrequency-tagged emission; FACE: frequency-comb acousto-optic coherent encoding. DOP: degree of polarization; SOP: state of polarization. Domains carried through unchanged are omitted.}
\end{tabular}
\end{table*}

\subsection{Node Budget}\label{sec:budget}

For both linear types, $\mathrm{rank}\,\mathbf{T}\le\min(N_{\mathrm{in}},N_{\mathrm{out}})$. A downstream task requires only the task-relevant subspace of the input, of dimension $d_{\mathrm{task}}$, to be preserved, i.e., $\mathrm{rank}\,\mathbf{T}\ge d_{\mathrm{task}}$; hence
\begin{equation}
N_{\mathrm{out}}=N_s'N_t'N_\lambda'N_p'\;\ge\;\mathrm{rank}\,\mathbf{T}\;\ge\;d_{\mathrm{task}},
\label{eq:budget}
\end{equation} 
where full reconstruction requires $d_{\mathrm{task}}=N_{\mathrm{in}}$. This condition is necessary but not sufficient, because the task-relevant subspace must also avoid the null space of $\mathbf{T}$. In the presence of noise, $\mathrm{rank}\,\mathbf{T}$ should be read as the number of singular values of $\mathbf{T}$ above the noise level~\cite{Miller2019}. For a nonlinear PDT, $\mathbf{T}$ is replaced by the Jacobian $\partial\mathcal{T}/\partial\mathbf{x}_{\mathrm{in}}$, whose rank bounds the number of locally distinguishable input directions. As shown in Fig.~\ref{fig:volume}(a), a PDT reshapes the domain allocation from $\mathbf{n}_{\mathrm{in}}$ to $\mathbf{n}_{\mathrm{out}}$, and Eq.~\eqref{eq:budget} requires only that the total node count $N_{\mathrm{out}}$ remain at least $d_{\mathrm{task}}$. 
This condition constrains how nodes can be traded among domains. For example, if a PDT moves information from domain $a$ into domain $b$ while the other domains are fixed, domain $b$ must supply $N_b'\ge d_{\mathrm{task}}/\prod_{c\ne b}N_c'$ nodes. These nodes have different costs in each domain, such as ports and detectors in space, modulation rate and acquisition time in time, and channels in wavelength.
Comparing $N_{\mathrm{out}}$ with $N_{\mathrm{in}}$ gives three regimes.

\emph{Conservative PDT.} 
Here, $N_{\mathrm{out}}=N_{\mathrm{in}}$: the total node count is preserved while its allocation across domains changes. For a lossless, field-linear PDT, $\mathbf{T}$ is unitary, so that $\mathrm{rank}\,\mathbf{T}=N_{\mathrm{in}}$ and the input can be fully reconstructed. This extends two classical principles, each usually stated within individual domains, to the redistribution of nodes across S, T, $\lambda$, and P: first-order optical systems and their temporal counterparts reshape the space--bandwidth product~\cite{Lohmann1996,Salem2013}, and passive, lossless mode converters preserve the number of modes~\cite{Birks2015,Labroille2014}.

\emph{Compressive PDT.} Here, $d_{\mathrm{task}}\le N_{\mathrm{out}}<N_{\mathrm{in}}$. In-sensor computing rarely requires the full input, because a class label, an anomaly score, or a low-dimensional feature usually suffices. A compressive PDT therefore reduces the data in the physical layer, before detection and digitization, at the cost of a null space of dimension at least $N_{\mathrm{in}}-N_{\mathrm{out}}$. An engineered $\mathbf{A}$ can be trained jointly with the processor to keep the task-relevant features out of this null space, but it then becomes specific to the task. 
In contrast, a complex-medium $\mathbf{A}$ requires no training and acts as a fixed random projection. Such projections approximately preserve distances between sparse or low-dimensional signals, the property underlying compressive single-pixel imaging~\cite{Duarte2008}. 

\emph{Redundant PDT.} Here, $N_{\mathrm{out}}>N_{\mathrm{in}}$. The excess nodes add no information but serve two purposes. First, they improve robustness. For a random $\mathbf{T}$ with independent and identically distributed real entries of zero mean and finite fourth moment, the condition number $\kappa$ (the ratio of the largest to the smallest singular value) converges almost surely to $\tfrac{1+\sqrt{r}}{1-\sqrt{r}}$ as $N_{\mathrm{in}},N_{\mathrm{out}}\to\infty$ at a fixed ratio $r=N_{\mathrm{in}}/N_{\mathrm{out}}<1$~(see \cite{Bai1993_Limit} and references therein). For intensity-based PDTs, whose entries are nonnegative, this applies after the mean component is removed, e.g., by differential detection or mean subtraction in the readout.
Redundancy ($r\to 0$) thus lowers $\kappa$, which limits noise amplification in both reconstruction and trained readouts and makes the PDT tolerant to the attenuation or loss of individual nodes. Redundancy is also required when detection discards the phase, because recovering a complex field from intensities requires more measurements than unknowns~\cite{Shechtman2015}. Second, combined with nonlinear detection, a redundant PDT acts as a high-dimensional feature map that renders nonlinear task functions linearly separable for a trained readout, the principle underlying reservoir computing~\cite{Abdalla2026}.

Given the class properties in Section~\ref{sec:classes}, a permutation-type PDT is essentially conservative, whereas a mixing-type PDT can operate in all node-count regimes [Table~\ref{tab:elementary}, Fig.~\ref{fig:volume}(b)]. Because the sensing and processing allocations generally differ in total node count, as in the space-to-time PDT of Section~\ref{sec:s2t}, we focus on mixing-type PDTs, in particular complex-medium ones, in the following.

\section{Realizations by Complex-Medium Mixing}\label{sec:random}

This section reviews two realizations of complex-medium mixing PDTs that perform opposite node trades [Fig.~\ref{fig:volume}(a)]: a space-to-time PDT for image processing~\cite{Yamaguchi2023} and a time-to-space PDT for broadband detection~\cite{Ito2026,Ito2026rsa}.

\subsection{Space-to-Time PDT for Image Processing}\label{sec:s2t}

\subsubsection{Framework}

A space-to-time PDT encodes an image into a temporal signal, enabling the processor to receive the entire image through a single input port, regardless of the number of pixels. This approach shares the advantages of single-pixel and ghost imaging~\cite{Edgar2019}, including data compression, low-light operation, imaging at wavelengths inaccessible to conventional image sensors, and classification without image reconstruction~\cite{Ota2018,Kanwal2026}.

For an object image $v(x,y)$ and a time-varying mask $\mathrm{Mask}(x,y,t)$, the encoded signal is
\begin{equation}
u(t)=\iint \mathrm{Mask}(x,y,t)\,v(x,y)\,dx\,dy.
\label{eq:s2t_signal}
\end{equation}
This PDT maps the node allocation $(N_s,1,1,1)$ to $(1,N_t',1,1)$. 
Here, the matrix element $A_{ji}$ in Eq.~\eqref{eq:static} represents the mask value at pixel $i$ in time slot $j$, and the transformation is compressive when $N_t'<N_s$. The mask can be applied on the illumination side, as structured illumination in active sensing, or on the collection side at an image plane, as in single-pixel cameras~\cite{Duarte2008}; Eq.~\eqref{eq:s2t_signal} holds in both cases. We adopt the former, in which the sensing map $\mathcal{S}$ and the PDT $\mathcal{T}$ in Eq.~\eqref{eq:chain} merge into a single active-sensing step.

\emph{Space--time trade.}
For a mask refresh rate $R_p$ and acquisition time $T_N$, the number of temporal samples is $N_t'=R_pT_N$. The compression ratio, defined as the ratio of acquired to input nodes, is
\begin{equation}
C=\frac{N_t'}{N_s}=\frac{R_pT_N}{N_s}.
\label{eq:s2t}
\end{equation}

\emph{High-speed masking.}
To overcome the mask-refresh-rate limit of conventional single-pixel and ghost imaging, speckle masks were switched at GHz rates~\cite{Hanawa2022}. In~\cite{Yamaguchi2023}, a narrow-linewidth CW laser, phase-modulated by a pseudorandom sequence (25~GSa/s, 16-GHz-bandwidth modulator), was launched into a multimode fiber, switching the masks at least three orders of magnitude faster than previous mask switching approaches~\cite{Hahamovich2021}. 

\emph{WDM-based parallelism.}
If independent masks are applied at $N_\lambda'$ wavelengths to a spectrally uniform object, WDM provides $N_\lambda'$ parallel measurements of the same $N_s$ pixels, changing the allocation to $(1,N_t',N_\lambda',1)$. The compression ratio then becomes $C=N_t'N_\lambda'/N_s$, reducing the acquisition time for a given $C$ by a factor of $N_\lambda'$. With five wavelength channels, 25-GHz speckle switching enabled ghost imaging at 100~Mfps for $28\times 28$-pixel images~\cite{Motooka2026}.

\subsubsection{Photonic Reservoir Processor}

\begin{figure}[!t]
\centering
\includegraphics[width=\columnwidth]{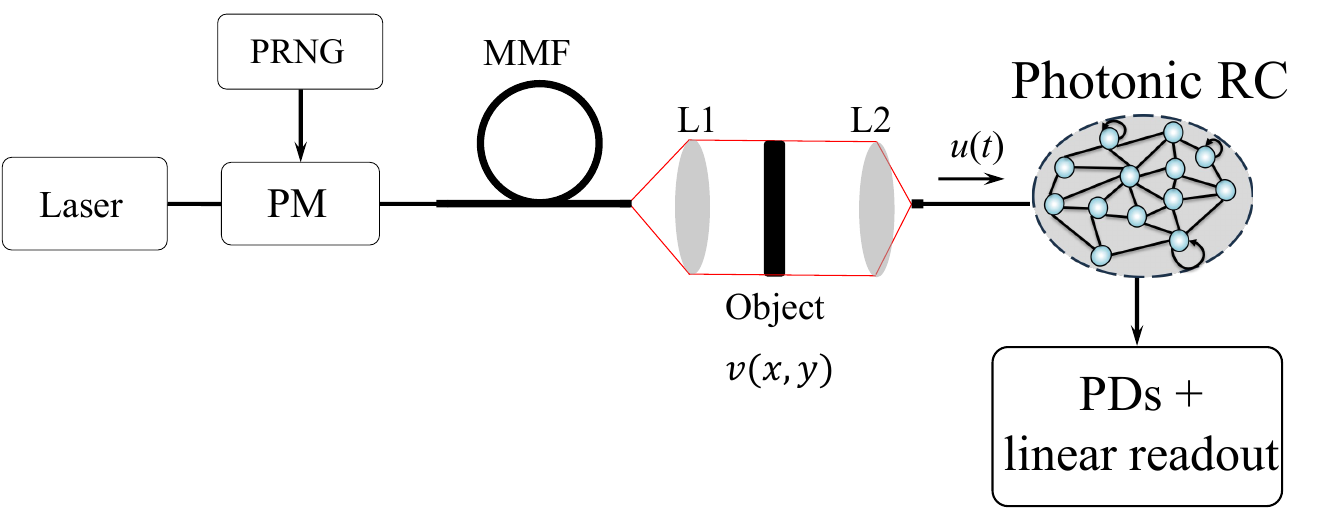}
\caption{Space-to-time PDT followed by a photonic reservoir computer (RC). PM: phase modulator; PRNG: pseudorandom number generator; MMF: multimode fiber; L1 and L2: lenses; PDs: photodetectors.}
\label{fig:s2t}
\end{figure}

The encoded signal $u(t)$ was input to a photonic reservoir through a single port (Fig.~\ref{fig:s2t}). The reservoir was a stadium-shaped silicon microcavity ($50\times 200~\mu\mathrm{m}$) coupled to 14 single-mode waveguides (one input and 13 outputs), in which chaotic multiple reflections form a random network with a memory of approximately 0.25~ns~\cite{Yamaguchi2023}. Five outputs ($M=5$) were detected, with square-law detection providing the nonlinearity, and a trained linear readout followed by a softmax function was applied to the outputs sampled at 25~GSa/s over $N_t'$ time slots during $T_N$. The overall system is thus a composite PDT [Eq.~\eqref{eq:compose}]: the speckle projection compresses $(N_s,1,1,1)$ into $(1,N_t',1,1)$, and the reservoir redistributes the result onto $(M,N_t',1,1)$, acting as a redundant T$\to$S PDT.

\subsubsection{Results}

\begin{figure}[!t]
\centering
\includegraphics[width=\columnwidth]{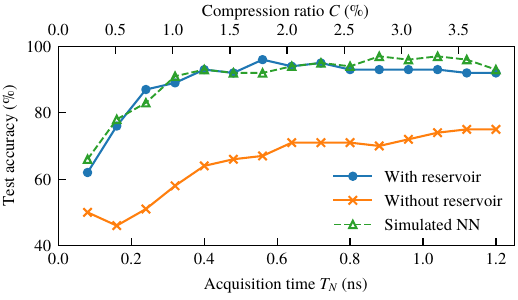}
\caption{Classification accuracy for four-class handwritten digits versus acquisition time $T_N$ (top axis: compression ratio $C$), obtained with and without the reservoir and with a simulated neural network of the same size. Adapted from~\cite{Yamaguchi2023} (Fig.~3(a), replotted), licensed under CC BY 4.0 (https://creativecommons.org/licenses/by/4.0/).}
\label{fig:s2t_result}
\end{figure}

Four-class MNIST digits ($28\times 28$ pixels), displayed as objects on a digital micromirror device (DMD), were encoded into a time-domain signal $u(t)$ at 25~GSa/s. With the reservoir, the accuracy exceeded 90\% at $T_N=0.4$~ns ($N_t'=10$, $C\approx1.28\%$), which is higher than that of a linear classifier applied directly to $u(t)$ and comparable to that of a simulated neural network of the same size (Fig.~\ref{fig:s2t_result}). This gain arises from the memory of the reservoir and its $M$ square-law-detected outputs, which provide the high-dimensional feature map described in Section~\ref{sec:budget}. The system also demonstrated microsecond-scale tracking of digit switching, crack detection in concrete images without image reconstruction, and WDM-based image reconstruction ($N_\lambda'\ge 4$) at $T_N=0.8$~ns using a decoder trained on the image distribution.

Although the readout was electronic in this demonstration, on-chip optical readout has been demonstrated in photonic reservoirs~\cite{Ma2023} and all-optical signal processors~\cite{Wang2026_Science}. These advances could provide a basis for fully optical image processing from sensing to output. Indeed, an all-photonic system integrating a photonic reservoir and an optical readout layer on a single chip has demonstrated dynamic image classification through a composite S$\to$T$\to$S$\to$T PDT~\cite{Nakayama2026}.

\subsection{Time-to-Space PDT for Broadband Detection}\label{sec:t2s}

\subsubsection{Framework}

A time-to-space PDT can overcome the bandwidth mismatch between fast optical signals and electronic detection and processing by distributing temporal nodes across multiple low-bandwidth channels. Interference within the reservoir also converts optical phase variations into intensity fluctuations without an external interferometer.

\begin{figure}[!t]
\centering
\includegraphics[width=\columnwidth]{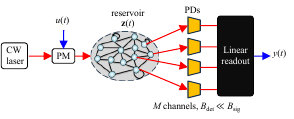}
\caption{Time-to-space PDT for broadband detection with narrowband detectors. Abbreviations as in Fig.~\ref{fig:s2t}.}
\label{fig:t2s}
\end{figure}

Let $u(t)$ be a target signal with bandwidth $B_{\mathrm{sig}}$, driving a reservoir with complex state $\mathbf{z}(t) \in \mathbb{C}^M$ governed by $d\mathbf{z}/dt=G(\mathbf{z},u)$ (Fig.~\ref{fig:t2s}). The intensities of $M$ output nodes, $\mathbf{I}(t)=(|z_1(t)|^2,\dots,|z_M(t)|^2)^{\top}$, are detected with bandwidth $B_{\mathrm{det}}\ll B_{\mathrm{sig}}$, yielding $\mathbf{s}(t)=\mathrm{LPF}(\mathbf{I}(t))\in\mathbb{R}^{M}$, where LPF denotes low-pass filtering with cutoff $B_{\mathrm{det}}$.
The input waveform is reconstructed using a linear readout with $L$ delay taps:
\begin{equation}
y(j\Delta t)=\sum_{k=0}^{L-1}\mathbf{w}_k^{\top}
\mathbf{s}\big((j-k)\Delta t\big),
\label{eq:t2s_readout}
\end{equation}
where $\Delta t$ is the sampling interval, and the weights are determined by least squares using mutually orthogonal random training waveforms band-limited to $B_{\mathrm{sig}}$. Reconstruction performance is evaluated by the normalized mean-squared error (NMSE) on test waveforms independent of the training set.

\subsubsection{Results}
\begin{figure}[!t]
\centering
\includegraphics[width=0.8\columnwidth]{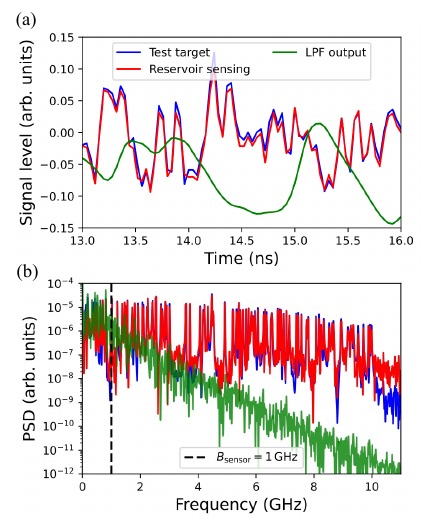}
\caption{Reconstruction of a 10-GHz test signal by reservoir sensing, i.e., the time-to-space PDT with a linear readout, from reservoir outputs filtered at $B_{\mathrm{sensor}}=B_{\mathrm{det}}=1$~GHz. (a) Test target, LPF output (the target detected directly with bandwidth $B_{\mathrm{sensor}}$), and the waveform reconstructed by reservoir sensing. (b) Corresponding power spectral densities (PSDs). Adapted from~\cite{Ito2026} (doi: 10.1364/OE.581652) \copyright~2026 Optica Publishing Group.}
\label{fig:t2s_result}
\end{figure}

With a silicon microcavity reservoir of the same type as in Section~\ref{sec:s2t}, a 10-GHz random signal was reconstructed with an NMSE of 0.083 from seven outputs filtered by a second-order Butterworth filter with a 1-GHz cutoff (Fig.~\ref{fig:t2s_result})~\cite{Ito2026}. For photodetectors with a sharper 1.2-GHz cutoff, WDM increased the channel count: three wavelengths provided 27 equivalent channels, enabling reconstruction of a 10-GHz waveform with an NMSE of 0.25.

The same PDT also applies when the ADC sampling rate, rather than the detection bandwidth, is the limit~\cite{Ito2026rsa}: waveforms up to 12.5~GHz, four times the Nyquist frequency of each ADC, were reconstructed from four 6.25-GSa/s ADCs.

\subsubsection{Interpretation and Limitations}\label{sec:t2s_lim}
In the PDT framework, the node allocation $(1,N_t,1,1)$ is mapped onto $(M,N_t',1,1)$ with $N_t'<N_t$. A rough estimate of the required channel count follows from Eq.~\eqref{eq:budget}. With $N_t\simeq 2B_{\mathrm{sig}}T_{\mathrm{w}}$ and, for an ideal cutoff, $N_t'\simeq 2B_{\mathrm{det}}T_{\mathrm{w}}$, full reconstruction ($d_{\mathrm{task}}=N_t$) requires $MN_t'\ge N_t$, i.e., $M\ge B_{\mathrm{sig}}/B_{\mathrm{det}}$. This condition is necessary for an ideal cutoff in the noise-free limit.
In practice, the relevant quantity is the number of singular values of the Jacobian above the noise level (Section~\ref{sec:budget}), which decreases as the SNR per channel falls or as the reservoir outputs become correlated. 
With the second-order Butterworth filter, however, seven channels sufficed despite the ideal-cutoff estimate $M \ge 10$, indicating that the components above $B_\mathrm{det}$ were recovered through the residual response beyond the cutoff, which the gentle roll-off of this filter keeps above the noise level.
With the sharper 1.2-GHz cutoff, 27 channels were used, above the estimate $M\ge 8.3$.

Sub-Nyquist sampling also acquires signals beyond the electronic bandwidth, by mixing each channel with a designed waveform~\cite{Mishali2010}; the reservoir-based PDT instead mixes the signal passively, without such waveforms. Its present accuracy is modest, with an NMSE of 0.083 corresponding to an SNR of about 11~dB. The main limitation is scattering loss from the cavity, which lowers the SNR per channel. Because adding channels further divides the optical power, this loss also limits how far the bandwidth can be extended. Using lower-loss reservoirs with a sufficient bandwidth, optical signals approaching 100~GHz could be targeted, for which the node budget requires at least ten 10-GHz channels.

\section{Challenges and Outlook}\label{sec:discussion}

The elementary PDTs listed in Table~\ref{tab:elementary} vary widely in their level of maturity. Conversions among space, time, and wavelength have been demonstrated in numerous configurations, whereas those involving polarization remain relatively underexplored. Moreover, several PDTs rely on bulk optical components, such as diffraction gratings and acousto-optic deflectors, and their integration into compact sensors and processors remains a challenge.

A PDT is beneficial only when it outperforms the optoelectronic route it replaces, such as the O/E/O round trip described in Section~\ref{sec:intro} or detection with broadband detectors and high-speed ADCs. Its savings in latency, bandwidth, and energy must outweigh its insertion loss, added latency, and the energy consumed by its optical sources and modulators. This trade-off should be assessed by benchmarking complete sensor-to-readout pipelines against such alternatives, rather than individual components.

A PDT must also be compatible with the connected devices. Interference-based processors require mutually coherent inputs at a common wavelength. For example, an AWG ($\lambda\to$S)~\cite{Smit1996} can directly feed an intensity-based processor, but not an interference-based one. A time-domain PDT may require a common clock. In the space-to-time PDT, for example, the input need not be synchronized with optical pulses, but the mask switching must be synchronized with the sampling of the processor outputs. 
These outputs must be sampled at high rates (Section~\ref{sec:s2t}); however, cascading a time-to-space PDT (Section~\ref{sec:t2s}) could reduce the required detection bandwidth by distributing the temporal nodes across multiple lower-bandwidth channels.
In addition, the optical power per output node, reduced by the insertion loss of the PDT and by the division of power among nodes, must fall within the dynamic range of the downstream device.

These considerations become more important when PDTs are used to interconnect photonic processors that operate in different optical domains, e.g., wavelength in wavelength-multiplexed tensor cores~\cite{Feldmann2021}, space in on-chip photonic neural networks~\cite{Ashtiani2022}, and time in delay-based reservoirs~\cite{Duport2016}. Because individual processors have limited port counts, bandwidths, and channel counts, scaling up requires several processors to work together. Bidirectional PDTs would allow them to exchange intermediate optical signals while each operates in the domain it handles most efficiently, so that they can function as one larger system. Some reciprocal PDTs, including AWGs, could serve as a basis for such bidirectional links, although realizing practical links remains an open challenge. 
In addition to processor interconnection, PDTs could enable a single processor to serve multiple sensors whose information is encoded in different optical domains, by directing signals from different PDT paths to the same processing lane (Fig.~\ref{fig:concept}).

Finally, in the implementations of Section~\ref{sec:random}, the PDT configuration is fixed and only the readout is trained. Recent advances in end-to-end training of physical neural networks~\cite{Wright2022,Momeni2025} suggest that the PDT itself could be optimized jointly with the processor and readout, at the cost of the task generality of a fixed random PDT.

\section{Conclusion}
We proposed photonic domain transformation (PDT) as a framework for relocating information among space, time, wavelength, and polarization to match the domains of interconnected optical devices, such as sensors and processors. By describing PDTs as compositions of elementary transformations, we formulated a necessary node-budget condition and matrix representations that describe established domain conversions within a common framework, and showed that, unlike permutation-type PDTs, mixing-type PDTs can operate nontrivially in all node-count regimes.
Space-to-time and time-to-space implementations based on complex-medium mixing demonstrated the trade-offs between spatial ports and temporal bandwidth, and between detector bandwidth and spatial channels, respectively. By treating the physical domain of a signal as a design variable rather than a fixed property of the input, PDT could enable the joint design of sensing, representation, and computation in photonic systems.

\section*{Acknowledgment}
This work was supported in part by JSPS KAKENHI under Grants JP22H05198, JP23K28157, JP22H05195, JP25H01129, JP25K22086, JP26K00899, and JP26K21733, and in part by JST CREST under Grant JPMJCR24R2.

\bibliography{references}

\end{document}